\documentclass[aip,jmp,amsmath,amssymb,preprint]{revtex4-2}
\usepackage{amsthm,mathtools,booktabs,array,xcolor}
\usepackage[hidelinks]{hyperref}
\newtheorem{theorem}{Theorem}[section]
\newtheorem{proposition}[theorem]{Proposition}
\newtheorem{lemma}[theorem]{Lemma}

\theoremstyle{definition}
\newtheorem{definition}[theorem]{Definition}
\newtheorem{remark}[theorem]{Remark}
\newcommand{\lean}[1]{\nolinkurl{#1}}

\newcommand{\R}{\mathbb{R}}
\newcommand{\C}{\mathbb{C}}
\newcommand{\N}{\mathbb{N}}
\newcommand{\Q}{\mathbb{Q}}
\newcommand{\im}{\operatorname{Im}}
\newcommand{\re}{\operatorname{Re}}

\begin{document}

\title{Boundary-value clauses, integrability conventions, and the finite-mass condition in a formal statement of four-dimensional Yang--Mills theory}

\author{Shigemi Ohta}
\email{shigemiohta@gmail.com}
\altaffiliation{Formerly at Institute of Particle and Nuclear Studies, KEK. ORCID: 0000-0002-1783-3135.}
\affiliation{Independent researcher, Tokyo, Japan}

\date{24 December 2026}

\begin{abstract}
In November 2026 a working group of physicists and mathematicians published a machine-checked (Lean 4) specification of the existence half of the Jaffe--Witten Yang--Mills problem, together with a submission that satisfies it.
The mass-gap half of the problem asks, besides a positive gap, that the theory have a finite mass, i.e.\ that its energy--momentum spectrum not be concentrated at the vacuum.
On top of the public specification this finite-mass condition follows from the trace test it contains, provided the Euclidean correlation functions vanish when a zero field is inserted.
The specification does not require this: correlations need not be linear in the inserted field.
We study whether the property is nevertheless forced by the specification's analytic-continuation clauses, and reduce the question to a statement of pure analysis, a boundary-value uniqueness property (BU) for functions holomorphic in the ordered tube whose values at imaginary times are smooth.
We prove that BU holds for one insertion and fails for two or more.
The failure rests on the convention, standard in formal mathematics, that the integral of a non-integrable function is zero, together with the absence of any regularity of the continuation in the spatial variables: the boundary clause can then be satisfied vacuously.
For the construction actually accepted by the working group the correlations are multilinear by construction, and we prove that it satisfies the finite-mass condition.
All results are formally verified in Lean~4 with Mathlib, using only the standard axioms.
\end{abstract}

\maketitle

\noindent\emph{The following article has been submitted to Journal of Mathematical Physics. After it is published, it will be found at \url{https://pubs.aip.org/aip/jmp}.}

%======================================================================
\section{Introduction}\label{sec:intro}

The Clay Millennium problem on Yang--Mills theory, as formulated by Jaffe and Witten~\cite{JW}, asks for a nontrivial quantum Yang--Mills theory on $\R^4$ for every compact simple gauge group, satisfying axioms at least as strong as those of Wightman~\cite{SW} or Osterwalder--Schrader~\cite{OS1,OS2}, and for a proof that it has a mass gap $\Delta>0$.
The formulation also requires that the mass $m$, the supremum of such $\Delta$, be finite; in spectral terms, the energy--momentum spectrum must not be concentrated at the origin.

In 2026 the problem acquired a formal counterpart.
A working group (M.~R.~Douglas, D.~J.~Gross, A.~Jaffe, I.~R.~Klebanov, N.~Nekrasov) published a Lean~4 specification of the existence half, \lean{JointExistence}, together with a submission from OpenAI that proves it~\cite{YMG}.
According to the group's assessment, the submission constructs a relativistic quantum field theory satisfying the Wightman axioms as a scaling limit of four-dimensional Wilson lattice gauge theory~\cite{Wilson} for every simple compact gauge group; uniqueness of the infinite-volume limit and the mass gap are not claimed.

The present author wrote a formal statement of the mass-gap half on top of the public definitions, without modifying them.
In doing so a gap appeared already at the level of the finite-mass condition.
The specification contains a \emph{trace test}: the two-point function of a centred field $\Theta$ of dimension four must have the short-distance behaviour $r^8(\log r^{-1})^2\,\langle\Theta\Theta\rangle(r)\to 3\dim\mathfrak g/\pi^4\neq0$.
If $\Theta$ were the zero vector one would like to conclude that its two-point function vanishes, contradicting the test; and $\Theta\neq0$ implies finite mass (Proposition~\ref{prop:finitemass}).
But the specification's correlation functions are arbitrary functions of the inserted field: nothing requires them to vanish on the zero field.

This paper studies whether the missing property is nevertheless implied by the specification.
The specification ties the Euclidean correlations to the Wightman distributions through an analytic continuation into the ordered tube, with a boundary clause and a ``root'' clause at imaginary times.
Since the Wightman fields \emph{are} linear in their labels, the boundary values for a configuration containing a zero field vanish.
Whether this forces the Euclidean correlation itself to vanish is a uniqueness question for boundary values, which we isolate as a property BU of pure analysis (Definition~\ref{def:BU}).

Our results are as follows.
\begin{enumerate}
\item BU, together with the reconstruction clauses, implies the needed vanishing and hence finite mass for every hierarchy satisfying the specification (Theorem~\ref{thm:BUtoMass}).
\item Without smoothness of the values at imaginary times, BU is false (Proposition~\ref{prop:naive}).
\item With that smoothness, which the specification supplies, BU holds for one insertion (Theorem~\ref{thm:n1}).
\item It fails for two insertions (Theorem~\ref{thm:n2}), and the same construction works for any number $n\ge2$.
\item For the construction accepted by the working group the correlation functions are multilinear by construction; it therefore satisfies the finite-mass condition (Theorem~\ref{thm:accepted}).
\end{enumerate}
The counterexamples exploit two features of the specification taken together.
The integral in the boundary clause is the Bochner integral, which by convention equals $0$ for non-integrable functions, and no regularity of the continuation in the spatial variables is required.
A continuation that is wild enough near the real boundary satisfies the boundary clause vacuously.
For $n=1$ the real points lie inside the domain of holomorphy and a Baire-category argument restores enough regularity; for $n\ge2$ they lie on the boundary of the tube and the argument breaks down.

None of this affects the physical content of the accepted construction, for which the gap is closed by item~5.
It does show that the public specification, read literally, admits continuations that a physicist would not regard as boundary values of anything, and that the finite-mass condition of Jaffe and Witten does not follow from it without an additional hypothesis.
Natural repairs are discussed in Section~\ref{sec:concl}.

All results are formalized in Lean~4~\cite{Lean4} with Mathlib~\cite{Mathlib}; every theorem quoted depends only on the axioms \lean{propext}, \lean{Classical.choice} and \lean{Quot.sound}.
Lean names are given in typewriter font; Section~\ref{sec:formal} lists files and line counts.
The proofs in the text are written to be read without the formal sources.

%======================================================================
\section{The formal setting}\label{sec:setting}

We summarize the parts of the public specification~\cite{YMG} (files \lean{PublicTheory.lean}, \lean{PublicWilson.lean}, \lean{ChallengeSpec.lean}) that enter our arguments.
Spacetime is $\R^4$ with Euclidean norm; the last coordinate is time, $x=(\vec x,x^0)$.
Configurations of $n$ points form $\mathcal P_n=(\R^4)^n$ with the Euclidean norm.
Test functions are complex Schwartz functions on $\R^4$.

\paragraph{Wightman theories.}
A Wightman theory consists of a Hilbert space with a dense domain and a vacuum $\Omega$, a complex vector space of field labels $L$, and a field map $L\ni\ell\mapsto\phi_\ell(f)$ that is \emph{complex linear in the label} $\ell$ (and in the test function $f$), together with a translation action, an energy--momentum spectral measure $E$ on $\R^4$, and a Poincar\'e action.
The axioms W0--W3 include the spectral representation, positivity of energy, uniqueness of the vacuum, the domain and adjoint axioms, covariance, and locality.
The vacuum expectation of labels $\ell_1,\dots,\ell_n$ and tests $f_1,\dots,f_n$ is $W(\ell;f)=\langle\Omega,\phi_{\ell_1}(f_1)\cdots\phi_{\ell_n}(f_n)\Omega\rangle$.
By linearity, $W(\ell;f)=0$ whenever some $\ell_j=0$ (\lean{vacuumExpectation_eq_zero}).

\paragraph{Finite mass.}
Following Jaffe and Witten, we say that a theory has \emph{finite mass} (\lean{HasFiniteMass}) if the spectral projection $E(\{p:\ p^0>0\})$ is nonzero.
A gap $\Delta>0$ means $E(\{p:\ 0<p^0<\Delta\})=0$; the mass $m$ is finite exactly when the spectrum is not concentrated at $p=0$.

\paragraph{Hierarchies.}
For a gauge group $G$ and a family $C$ of Wilson lattice theories, a \emph{hierarchy} $T$ consists of:
a Wightman theory with labels $L$;
finite-dimensional complex spaces $\mathcal F_d$ of fields of dimension $d\in\N$ with linear maps $\iota_d:\mathcal F_d\to L$;
a compact metric space $X$ of characters with a probability measure and a selected character $\chi_*$;
\emph{correlation functions}
\[
C_s(a;x)\in\C,\qquad s\in X\cup\{\mathrm{none}\},\quad a=(a_1,\dots,a_n),\ a_j=(d_j,v_j)\in\textstyle\bigsqcup_d\mathcal F_d,\quad x\in\mathcal P_n;
\]
an \emph{analytic continuation}
\[
F_a(z,\xi)\in\C,\qquad z\in\C^n,\ \xi\in(\R^3)^n;
\]
operator-product-expansion coefficients; and a centred trace field $\Theta\in\mathcal F_4$.
Nothing in the definition or in the axioms below requires $C_s(a;x)$ or $F_a$ to be linear, or even to vanish, in a field argument $v_j$.

\paragraph{Reconstruction clauses.}
Among the clauses of \lean{Reconstructed} we use the following.
Write $\mathcal T_n=\{z\in\C^n:\ \im z_1<\dots<\im z_n\}$ for the ordered tube.
\begin{itemize}
\item (\lean{analytic}) For each $\xi$, $z\mapsto F_a(z,\xi)$ is holomorphic on $\mathcal T_n$.
\item (\lean{root}) If $t_1<\dots<t_n$, then $F_a(it,\xi)=C_{\chi_*}(a;(\xi,t))$.
\item (\lean{boundary}) For every strictly increasing $\eta\in\R^n$ and tests $f_1,\dots,f_n$,
\[
\lim_{r\downarrow0}\int_{\mathcal P_n}F_a\big(t+ir\eta,\ \xi\big)\prod_j f_j(\xi_j,t_j)\,dx=W\big(\iota a;f\big),
\]
where $x=(x_1,\dots,x_n)$, $x_j=(\xi_j,t_j)$, and $\iota a=(\iota_{d_1}v_1,\dots,\iota_{d_n}v_n)$.
\item (\lean{smooth}) $x\mapsto C_s(a;x)$ is $C^\infty$ on configurations of pairwise distinct points.
\item (\lean{faithful}, \lean{injective}) The field map is faithful and each $\iota_d$ is injective.
\end{itemize}
The integral in the boundary clause is the Bochner integral of Mathlib.
For a function that is not integrable it is \emph{defined} to be $0$.
This convention is harmless when integrability is guaranteed by other hypotheses; here it is not.

\paragraph{Trace test.}
The clause \lean{TraceTest} requires $\langle\Omega,\phi_{\iota\Theta}(f)\Omega\rangle=0$ for all $f$ (centring), and
\[
\lim_{r\downarrow0} r^8(\log r^{-1})^2\,C_{\chi_*}\big((4,\Theta),(4,\Theta);\,x(r)\big)=\frac{3\dim\mathfrak g}{\pi^4}>0,
\]
where $x(r)$ places the two insertions at times $\mp r/2$ on the time axis; it also excludes certain free-field profiles.
\lean{Properties} combines convergence from the Wilson family, \lean{Reconstructed}, an operator product expansion and \lean{TraceTest}; \lean{JointExistence} asserts that for every simple $G$ there is a Wilson family and, along a refinement of every volume sequence, a hierarchy with \lean{Properties}.

%======================================================================
\section{From the trace test to finite mass}\label{sec:mass}

\begin{proposition}[\lean{hasFiniteMass_of_traceTest}]\label{prop:finitemass}
Let $T$ satisfy \lean{Reconstructed} and the centring part of the trace test.
If $\Theta\neq0$, then $T$ has finite mass.
\end{proposition}
\begin{proof}
Suppose $E(\{p^0>0\})=0$.
By positivity of energy the spectral measure is concentrated on the closed forward cone, so it is concentrated at $p=0$.
Every diagonal measure is then a point mass at the origin, whence $\langle\psi,U(a)\psi\rangle=\|\psi\|^2$ and $U(a)\psi=\psi$ for all states $\psi$ and translations $a$.
Uniqueness of the vacuum makes the Hilbert space one-dimensional.
A centred field annihilates $\Omega$ in that case, so $\phi_{\iota\Theta}=0$; faithfulness and injectivity of $\iota_4$ give $\Theta=0$.
\end{proof}

The natural route to $\Theta\neq0$ goes through linearity.

\begin{definition}[\lean{SlotLinear}, \lean{SelectedZeroSlot}]
$T$ has \emph{linear slots} if every $C_s(a;x)$ is complex linear in the field of each slot, the dimensions being fixed.
$T$ has \emph{zero slots at the selected character} if $C_{\chi_*}(a;x)=0$ whenever the times of $x$ are strictly increasing and some $v_j=0$.
\end{definition}

Linear slots imply zero slots at the selected character (\lean{slotLinear_zeroSlot}).

\begin{proposition}\upshape(\lean{centeredTrace_ne_zero_of_zeroSlot},\hfil\break\lean{hasFiniteMass_of_zeroSlot}).\itshape\ 
If $T$ satisfies the trace test and has zero slots at the selected character, then $\Theta\neq0$, and hence $T$ has finite mass.
\end{proposition}
\begin{proof}
If $\Theta=0$, the two-point function in the trace test has a zero field in a slot at time-ordered points ($-r/2<r/2$), so it vanishes identically, contradicting the positive short-distance limit.
\end{proof}

The question is therefore whether the specification forces zero slots.
The vanishing of $W$ on zero labels and the boundary clause say that, for $a$ containing a zero field, the boundary values of $F_a$ vanish; the root clause identifies $F_a$ at imaginary times with $C_{\chi_*}$.
What is missing is uniqueness of boundary values.

\begin{definition}[\lean{BoundaryUniqueness}]\label{def:BU}
\emph{BU} is the following statement, for all $n\in\N$ and all functions $F:\C^n\times(\R^3)^n\to\C$.
Assume:
\begin{enumerate}
\item[(a)] for each $\xi$, $F(\cdot,\xi)$ is holomorphic on $\mathcal T_n$;
\item[(b)] the map $x=((\xi_j,t_j))_j\mapsto F(it,\xi)$ is $C^\infty$ on $\{t_1<\dots<t_n\}$;
\item[(c)] for every strictly increasing $\eta$ and all tests $f_j$, $\int_{\mathcal P_n}F(t+ir\eta,\xi)\prod_jf_j(\xi_j,t_j)\,dx\to0$ as $r\downarrow0$.
\end{enumerate}
Then $F(it,\xi)=0$ whenever $t_1<\dots<t_n$.
The same statement without (b) is called \emph{naive BU} (\lean{NaiveBoundaryUniqueness}).
\end{definition}

\begin{theorem}\label{thm:BUtoMass}\upshape(\lean{zeroSlot_of_boundaryUniqueness}, \lean{Properties.hasFiniteMass_of_boundaryUniqueness}).\itshape\ 
If BU holds, every hierarchy satisfying \lean{Reconstructed} has zero slots at the selected character; hence every hierarchy with \lean{Properties} has finite mass.
\end{theorem}
\begin{proof}
Let $a$ contain a zero field and take $F=F_a$.
Hypothesis (a) is the analytic clause.
For (b), the root clause expresses $F(it,\xi)$ as $C_{\chi_*}(a;x)$ on time-ordered configurations; these consist of distinct points, where $C_{\chi_*}(a;\cdot)$ is smooth.
For (c), the boundary clause gives the limit $W(\iota a;f)$, which is $0$ because $\iota$ maps the zero field to the zero label and $W$ is linear in each label.
BU yields $F(it,\xi)=0$, and the root clause transfers this to $C_{\chi_*}(a;x)$.
\end{proof}

%======================================================================
\section{Boundary-value uniqueness}\label{sec:BU}

\subsection{Without smoothness}

\begin{proposition}[\lean{not_naiveBoundaryUniqueness}]\label{prop:naive}
Naive BU is false.
\end{proposition}
\begin{proof}
Take $n=1$ and $F(z,\xi)=1$ if $\xi=0$, $F(z,\xi)=0$ otherwise.
For each $\xi$, $F(\cdot,\xi)$ is constant, hence entire.
The integrand in (c) vanishes outside $\{\xi=0\}$, a proper linear subspace of $\R^4$, which is Lebesgue-null; the integrals are $0$ for every $r$.
But $F(it,0)=1$.
\end{proof}

The example uses no property of the integration convention; it only uses that $F$ is unconstrained in $\xi$.
Hypothesis (b) excludes it, and it is supplied by the specification.

\subsection{One insertion}

\begin{theorem}[\lean{boundaryUniqueness_one}]\label{thm:n1}
BU holds for $n=1$.
\end{theorem}

For $n=1$ the ordered tube is all of $\C$ and the strictly increasing heights include $\eta=0$, so (c) says in particular that the real-time values have vanishing integral against every test function.
\begin{proof}
For $s\in\R^3$ let $a_k(s)$ be the Taylor coefficients at $0$ of the entire function $w\mapsto F(wi,s)$.
Since $a_k(s)=\partial_t^kF(it,s)|_{t=0}/(i^kk!)$ and $F(it,s)$ is $C^\infty$ in $(t,s)$, each $a_k$ is continuous.

\emph{Step 1 (Baire).}
Let $A(s)=\sup_k|a_k(s)|2^k$.
It is finite for every $s$ because $F(\cdot,s)$ is entire, and lower semicontinuous as a supremum of continuous functions.
The closed sets $\{A\le m\}$, $m\in\N$, cover $\R^3$, so by the Baire category theorem the union of their interiors is dense.

\emph{Step 2 (local regularity).}
On an open set $V$ where $A\le m$, the Taylor series converges uniformly for $|w|\le1$ with $|F(wi,s)|\le2m$, so the real-time values $(t,s)\mapsto F(t,s)$ are continuous on $(-1,1)\times V$.

\emph{Step 3 ($\eta=0$).}
With $\eta=0$ the integral in (c) does not depend on $r$, so it is $0$.
For tests supported in $(-1,1)\times V$ the integrand is genuinely integrable, so the convention plays no role; hence $F(t,s)=0$ on $(-1,1)\times V$.

\emph{Step 4.}
For $s\in V$ the entire function $F(\cdot,s)$ vanishes on a real interval, hence identically; in particular $F(it,s)=0$ for all $t$.
The union of the sets $V$ is dense and $F(it,s)$ is continuous, so $F(it,s)=0$ everywhere.
\end{proof}

\subsection{Two insertions}

\begin{theorem}[\lean{BU2.not_boundaryUniqueness}]\label{thm:n2}
BU is false; a counterexample exists with $n=2$.
\end{theorem}

We write $w=z_2-z_1$ and let $F$ depend only on $w$ and on the spatial point $s=\xi_1\in\R^3$ of the first insertion.
The ordered tube $\{\im z_1<\im z_2\}$ maps onto the upper half-plane $\mathbb H=\{\im w>0\}$.
Time-ordered imaginary times correspond to $w=i\tau$, $\tau=t_2-t_1>0$; boundary points with heights $\eta_1<\eta_2$ correspond to $w=\sigma+iy$ with $\sigma=t_2-t_1\in\R$ and $y=r(\eta_2-\eta_1)\downarrow0$.
The real points thus lie on $\partial\mathbb H$, not in the domain of holomorphy.

\paragraph{Centres.}
Choose points $p_k\in\R^3$ and reals $x_k\neq0$ ($k\in\N$) such that the $p_k$ are pairwise distinct and the pairs $(p_k,x_k)$ are dense in $\R^3\times\R$.
For instance, enumerate $\Q^3\times\Q$ as $(\alpha_k,\beta_k)$ and put $p_k=\alpha_k+\sqrt2\,\beta_k e$ ($e$ a fixed unit vector) and $x_k=\beta_k$ (or $1$ if $\beta_k=0$); distinctness follows from the irrationality of $\sqrt2$ (\lean{cen_injective}, \lean{exists_close}).
Let $\varepsilon_k=\min(|x_k|/2,\ 1/(k+1))$.

\paragraph{The exponents.}
Let
\[
A_k(w)=\frac{i\varepsilon_k}{w-x_k}+\frac{i\varepsilon_k}{w+x_k}-1,\qquad w\in\mathbb H.
\]
\begin{lemma}[\lean{re_A}, \lean{re_A_le}, \lean{one_le_re_A}, \lean{A_axis}, \lean{axis_le}]\label{lem:A}
\begin{enumerate}
\item With $y=\im w>0$,
\[
\re A_k(w)=\frac{\varepsilon_k y}{|w-x_k|^{2}}+\frac{\varepsilon_k y}{|w+x_k|^{2}}-1\le \frac{2\varepsilon_k}{y}-1 .
\]
\item If $0<y\le\varepsilon_k/4$ and $|\sigma-x_k|\le y$, then $\re A_k(\sigma+iy)\ge1$.
\item On the imaginary axis $A_k$ is real: $A_k(i\tau)=2\varepsilon_k\tau/(\tau^2+x_k^2)-1=:-D_k(\tau)$, and $D_k(\tau)\ge\tfrac12$ for all real $\tau$.
\end{enumerate}
\end{lemma}
\begin{proof}
(1) $\re\big(i\varepsilon/(w\mp x)\big)=\varepsilon\,\im w/|w\mp x|^2\le\varepsilon/\im w$.
(2) Here $|w-x_k|^2\le2y^2$, so the first term is at least $\varepsilon_k/(2y)\ge2$, and the second is nonnegative.
(3) Combining the two fractions gives the formula; $2|\tau||x_k|\le\tau^2+x_k^2$ and $\varepsilon_k\le|x_k|/2$ give $2\varepsilon_k\tau/(\tau^2+x_k^2)\le\tfrac12$.
\end{proof}
The symmetric choice $\pm x_k$ is made so that $A_k$ is real on the imaginary axis.

\paragraph{The terms.}
Let $g_k(w,s)=\exp\big(A_k(w)/|s-p_k|^2\big)$ for $s\neq p_k$ and $g_k(w,p_k)=0$.
For fixed $s$ it is holomorphic on $\mathbb H$.
On the imaginary axis, with $\psi(u)=e^{-1/u}$ for $u>0$ and $\psi(u)=0$ for $u\le0$ (Mathlib's \lean{expNegInvGlue}),
\[
g_k(i\tau,s)=G_k(\tau,s):=\psi\big(|s-p_k|^2/D_k(\tau)\big)\qquad(\text{\lean{g_axis}}),
\]
which is $C^\infty$ on $\R\times\R^3$ as a composition of smooth maps (\lean{Gr_contDiff}), nonnegative, at most $1$, and positive for $s\neq p_k$.

\paragraph{Coefficients.}
\begin{lemma}[\lean{exists_coeff_contDiff}, \lean{contDiff_tsum_of_bounds}]\label{lem:coef}
Let $G_k$ be $C^\infty$ functions on a finite-dimensional real space $E$ and $b_k>0$ summable.
There are $c_k\in(0,b_k]$ such that $\sum_kc_kG_k$ is $C^\infty$.
\end{lemma}
\begin{proof}
Let $M_{k,m,j}$ bound the $m$-th derivative of $G_k$ on the closed ball of radius $j$, and $S_k=\sum_{m,j\le k}|M_{k,m,j}|$.
Put $c_k=b_k/(1+S_k)$.
For fixed $m$ and a ball of radius $R$, $c_k\|D^mG_k\|\le b_k$ on the ball as soon as $k\ge\max(m,\lceil R\rceil)$, so the derivatives of each order have summable bounds on every ball.
To conclude, multiply by a bump function equal to $1$ near a given point; the Leibniz rule turns local bounds into global ones, and the standard theorem on termwise differentiation of series with globally summable derivative bounds (Mathlib's \lean{contDiff_tsum}) applies.
\end{proof}
We apply it with $b_k=2^{-k}$, obtaining coefficients $c_k$, and set
\[
\Phi(w,s)=\sum_kc_k\,g_k(w,s),\qquad F(z,\xi)=\Phi(z_2-z_1,\xi_1).
\]

\paragraph{Hypotheses (a) and (b).}
If $\im w\ge\eta>0$, then by Lemma~\ref{lem:A}(1) every $k$ with $2\varepsilon_k\le\eta$ satisfies $\re A_k\le0$ and $|c_kg_k|\le c_k$.
Since $\varepsilon_k\le1/(k+1)$, only finitely many $k$ are excluded, and each of those satisfies $|g_k|\le\exp(2/(\eta|s-p_k|^2))$.
The series converges uniformly on $\{\im w>\eta\}$, so $\Phi(\cdot,s)$ is holomorphic on $\mathbb H$ for every $s$ (\lean{Phi_differentiableOn}), and $F$ satisfies (a) (\lean{Fc_holo}).
At imaginary times $F(it,\xi)=S(t_2-t_1,\xi_1)$ with $S=\sum_kc_kG_k$ real, which is $C^\infty$ by Lemma~\ref{lem:coef}; this is (b) (\lean{Fc_smooth}).
Moreover $S(\tau,s)\ge c_0G_0(\tau,s)>0$ for $s\neq p_0$ (\lean{S_pos}), so the conclusion of BU fails, for instance at $t=(0,1)$, $\xi_1=p_0+e$ with $|e|=1$.

\paragraph{Hypothesis (c) holds vacuously.}
\begin{lemma}[\lean{lower_bound}]\label{lem:lower}
Let $0<y\le\varepsilon_k/4$, $|\sigma-x_k|\le y$, and let $\Delta>0$ be such that $|p_j-p_k|\ge\Delta$ for all $j\ne k$ with $2\varepsilon_j>y$.
If $0<|s-p_k|\le\Delta/2$, then
\[
|\Phi(\sigma+iy,s)|\ \ge\ c_k\exp\!\big(|s-p_k|^{-2}\big)-K\sum_jc_j,\qquad K=\exp\!\big(8/(y\Delta^2)\big).
\]
\end{lemma}
\begin{proof}
By Lemma~\ref{lem:A}(2), $|g_k|=\exp(\re A_k/|s-p_k|^2)\ge\exp(|s-p_k|^{-2})$.
For $j\neq k$: if $2\varepsilon_j\le y$, then $\re A_j\le0$ and $|g_j|\le1$; otherwise $|s-p_j|\ge\Delta/2$ and $\re A_j\le2/y$, so $|g_j|\le K$.
\end{proof}

Now fix $\eta_1<\eta_2$ and tests $f_1,f_2$; write $\Psi(x)=f_1(x_1)f_2(x_2)$.
If $\Psi\equiv0$ the integrals vanish.
Otherwise choose $x^\ast$ with $\Psi(x^\ast)\ne0$ and $\delta>0$ such that $|\Psi|\ge c_0:=|\Psi(x^\ast)|/2$ on the ball of radius $\delta$ about $x^\ast$.
By density choose $k$ with $p_k$ close to the spatial point $\xi_1^\ast$ and $x_k$ close to $t_2^\ast-t_1^\ast$, and move $x^\ast$ by less than $\delta/2$ to a configuration $x^{\ast\ast}$ with $\xi_1^{\ast\ast}=p_k$ and $t_2^{\ast\ast}-t_1^{\ast\ast}=x_k$.
Let $0<r<\varepsilon_k/(4(\eta_2-\eta_1))$, so that $y=r(\eta_2-\eta_1)\le\varepsilon_k/4$.
Only finitely many $j$ satisfy $2\varepsilon_j>y$; choose $\Delta$ as in Lemma~\ref{lem:lower} (the $p_j$ are distinct), and let $\rho=\min(\delta/2,\,y/2,\,\Delta/2,\,1/2)$.
For $x$ in the ball $B$ of radius $\rho$ about $x^{\ast\ast}$ with $\xi_1\neq p_k$, write $u=|x-x^{\ast\ast}|$: then $|\xi_1-p_k|\le u$, $|\sigma-x_k|\le2u\le y$ and $|\Psi(x)|\ge c_0$.
Lemma~\ref{lem:lower} and $e^q\ge q^d/d!$ with $d=\dim\mathcal P_2=8$ give
\[
u^{-d}\ \le\ \frac{d!}{c_0c_k}\,\big|F(t+ir\eta,\xi)\Psi(x)\big|+\frac{d!\,K\sum_jc_j}{c_k}\qquad\text{for almost every }x\in B,
\]
the exceptional set $\{\xi_1=p_k\}$ being a translate of a proper subspace (\lean{ae_spatial_ne}).
If the integrand of (c) were integrable, the right-hand side would be integrable on $B$, and so would $|x-x^{\ast\ast}|^{-d}$.
But $|x|^{-d}$ is not integrable near the origin of a $d$-dimensional space: in polar coordinates it becomes $u^{d-1}u^{-d}=u^{-1}$ in the radius $u$ (\lean{not_integrableOn_ball_rpow}, using Mathlib's \lean{integrableOn_fun_norm_addHaar}).
Hence the integrand is not integrable for all $0<r<\varepsilon_k/(4(\eta_2-\eta_1))$, its Bochner integral is $0$ by convention, and (c) holds.
This completes the proof of Theorem~\ref{thm:n2}.

\begin{remark}
For $n\ge3$ the function $F(z,\xi)=\Phi(z_2-z_1,\xi_1)$ satisfies (a)--(c) by the same argument, with $d=4n$.
Only the case $n=2$, which suffices to refute BU, is formalized.
\end{remark}

\subsection{Why one and two insertions differ}
For $n=1$ the real points are interior to the domain of holomorphy, and the Baire argument produces a single open set of spatial points on which the function is bounded near the real axis.
For $n\ge2$ the same argument applied at height $y$ produces an open dense set $V_y$ of good spatial points, but $V_y$ depends on $y$.
In the counterexample the singular centre $p_k$ is active only for $y<\varepsilon_k$; as $y\downarrow0$ ever finer nets of active centres appear, and every fixed test function eventually has one in its support.

The counterexample is not an artefact of the smoothness hypothesis being too weak in the time variables: the values at imaginary times are real-analytic in $\tau$ and $C^\infty$ jointly.
What is missing is control of the continuation off the Euclidean section, uniformly in the spatial variables.
If the boundary integrands are required to be integrable for small $r$, or the continuation is required to have tempered growth near the real boundary locally uniformly in $\xi$, one is in the classical setting of boundary values of holomorphic functions in tubes~\cite{SW,Vladimirov,Hormander}, where uniqueness holds.
We have not formalized that positive result.

%======================================================================
\section{The accepted construction}\label{sec:accepted}

The accepted proof of \lean{JointExistence} (\lean{Solution.lean} in~\cite{YMG}) produces, for each simple gauge group and volume sequence, a hierarchy denoted \texttt{hierarchy F Q} (file \lean{HierarchyBridge.lean}).
Its correlation functions are
\[
C_s(a;x)=\mathcal M_{s}\big(d_1,\dots,d_n;x\big)(v_1,\dots,v_n),
\]
where $\mathcal M_s(d;x)$ (\lean{classMoment}) is, by its type, a complex multilinear form on $\mathcal F_{d_1}\times\dots\times\mathcal F_{d_n}$.
Its continuation is likewise a multilinear form (\lean{Waves.F}) evaluated on the labels $\iota_{d_j}v_j$.

\begin{lemma}[\lean{SlotGeneric.isLinearMap_update}]
Let $\mathcal M(e)$ be a multilinear form on $\prod_j\mathcal F_{e_j}$ for every $e\in\N^n$.
Then $(d_j,v_j)_j\mapsto\mathcal M(d)(v)$ is linear in $v_i$ when the dimension $d_i$ is held fixed.
\end{lemma}
The only subtlety is that the type of $v_i$ depends on $d_i$; the proof transports along the equality of dimension vectors.

\begin{theorem}[\lean{hierarchy_slotLinear}, \lean{jointExistence_slotLinear_finiteMass}]\label{thm:accepted}
The accepted hierarchy has linear slots.
Consequently, for every simple gauge group there is a Wilson family such that along a refinement of every volume sequence there is a hierarchy satisfying \lean{Properties}, having linear slots, and having finite mass.
\end{theorem}
The proof repeats the proof of \lean{jointExistence} in \lean{Solution.lean} and appends Section~\ref{sec:mass}.
It was checked against the submission at commit \lean{319ecd52} of~\cite{YMG}, after building its 18\,124 Lean jobs.
Theorem~\ref{thm:accepted} concerns only finite mass; it says nothing about a positive gap.

%======================================================================
\section{Formalization}\label{sec:formal}

The formalization uses Lean 4.32.0 and Mathlib at revision \lean{81a5d257}, the versions pinned by the specification.
The public definition files are used unmodified (byte-identical to the specification).
Table~\ref{tab:files} lists the files written for this paper.
Each theorem quoted in the text was audited with \texttt{\#print axioms}; all depend only on \lean{propext}, \lean{Classical.choice} and \lean{Quot.sound}.

\begin{table}[ht]
\centering
\small
\begin{tabular}{lrl}
\toprule
File & Lines & Main results \\
\midrule
\lean{MassGap.lean} & 289 & gap and finite-mass conditions \\
\lean{FiniteMass.lean} & 151 & Proposition~\ref{prop:finitemass} \\
\lean{TraceLinear.lean} & 84 & linear slots $\Rightarrow\Theta\neq0$ \\
\lean{OPEExact.lean} & 121 & OPE lemmas (imported, not used here) \\
\lean{SlotWeak.lean} & 158 & zero slots, BU, Theorem~\ref{thm:BUtoMass} \\
\lean{BUCounter.lean} & 90 & Proposition~\ref{prop:naive} \\
\lean{BUOne.lean} & 374 & Theorem~\ref{thm:n1} \\
\lean{BU2Gen.lean} & 164 & Lemma~\ref{lem:coef}, non-integrability of $|x|^{-d}$ \\
\lean{BU2Seq.lean} & 122 & centres \\
\lean{BU2Fun.lean} & 296 & Lemma~\ref{lem:A}, terms, holomorphy \\
\lean{BU2Low.lean} & 163 & Lemma~\ref{lem:lower}, null set \\
\lean{BU2Main.lean} & 294 & Theorem~\ref{thm:n2} \\
\lean{SlotGeneric.lean} & 73 & multilinear slot lemma \\
\lean{OpenAISlot.lean} & 48 & Theorem~\ref{thm:accepted} \\
\bottomrule
\end{tabular}
\caption{Lean files. The last two are compiled against the accepted submission; the others against the public definitions only.}
\label{tab:files}
\end{table}

The sources are available at Zenodo, \href{https://doi.org/10.5281/zenodo.25511230}{doi:10.5281/zenodo.25511230}.

%======================================================================
\section{Conclusions}\label{sec:concl}

The finite-mass condition of Jaffe and Witten follows from the public specification's trace test once correlation functions vanish on zero fields.
The specification does not impose this, and its analytic-continuation clauses do not force it by the route of boundary-value uniqueness: that route works for one insertion and fails for two.
The failure has a simple source.
The boundary clause is stated with the Bochner integral, which assigns $0$ to non-integrable functions, and nothing constrains the continuation in the spatial variables away from the Euclidean section.
A continuation can then satisfy the clause without having boundary values in any distributional sense.

We see three ways to close the gap in a future revision of the specification:
\begin{enumerate}
\item require linear slots explicitly, as in the present author's formal statement of the mass-gap half;
\item require the boundary integrands to be integrable for small $r$, or the continuation to be tempered near the real boundary locally uniformly in the spatial variables, which brings the clause into the classical setting where uniqueness holds;
\item state the boundary clause as convergence of distributions with an explicit growth bound.
\end{enumerate}
For the construction actually accepted, none of this is needed: its correlations are multilinear, and it has finite mass.
Whether the full set of public clauses, including the operator product expansion, forces zero slots by some other route remains open; a negative answer would require a hierarchy satisfying all of \lean{Properties} whose continuation behaves like the counterexample of Theorem~\ref{thm:n2} on zero fields.

\begin{acknowledgments}
The formal proofs in Lean and a first draft of this manuscript were produced with substantial assistance from Claude (Anthropic), an AI system, working under the author's direction. The author checked all statements, every theorem was verified by the Lean kernel, and the author takes full responsibility for the content.
\end{acknowledgments}

\section*{Author Declarations}
\subsection*{Conflict of Interest}
The author has no conflicts to disclose.
\subsection*{Author Contributions}
\textbf{Shigemi Ohta:} Conceptualization (lead); Formal analysis (lead); Investigation (lead); Software (lead); Validation (lead); Writing -- original draft (lead); Writing -- review \& editing (lead).

\section*{Data Availability}
The Lean source code that supports the findings of this study is openly available in Zenodo at \url{https://doi.org/10.5281/zenodo.25511230}.
The public specification and the accepted submission used in Section~\ref{sec:accepted} are available in the repository of Ref.~\onlinecite{YMG}.

\end{document}